# Documented False Conductors as Negative Labels for Copper Prospect Ranking in Massive Sulfide Exploration

Arya Kimiaghalam[1,2], Mohammad Parsa[1], Andrei Swidinsky[3]

*[1]Natural Resources Canada, Geological Survey of Canada, Ottawa, ON, Canada.*
*[2]Department of Physics, University of Toronto, Toronto, ON, Canada.*
*[3]Department of Earth Sciences, University of Toronto, Toronto, ON, Canada.*

**Abstract**

We introduce a drillhole-centred, geophysically informed formulation for the exploration of massive sulfide mineralization in which conventional assay-based positive prospectivity labels are contrasted with geologically characterized false-conductor negative labels. Non-target conductive materials, such as graphitic horizons, can produce electromagnetic anomalies resembling those associated with mineralization. Our task is to incorporate these geologically characterized false conductors as negative training labels for the purpose of copper prospectivity ranking. We utilize a large language model-assisted workflow that converts historical mineral assessment reports into traceable drillhole labels, including geologically verified false conductors such as graphitic horizons, and links them to local airborne electromagnetic and magnetic raster neighbourhoods. Therefore, the resulting classifier operates on a geophysically informed prospectivity problem involving contrasting geological drilling outcomes. A compact convolutional neural network trained on these labels was able to effectively discriminate between copper-enriched and false-conductor drillhole settings using local electromagnetic, magnetic, and structural raster data. The model achieved a pooled out-of-fold ROC-AUC of 0.733 under spatially grouped cross-validation, with a spatial-group bootstrap 95% confidence interval of 0.645 to 0.806. Results of this study demonstrate that in the context of local massive sulfide exploration, a classifier can distinguish potentially overlapping geophysical responses when provided with local geophysical observations linked to geological evidence. The workflow provided in this study forms a basis for future priority ranking of detected electromagnetic anomalies to support informed decision making in mineral exploration.

## 1. Introduction

Massive sulfide deposits represent economically significant mineral resources, supplying metals essential to industrial manufacturing, electrification, renewable energy infrastructure and global mineral supply chains (Shanks & Thurston, 2012). Growing demand for these commodities, coupled with rising exploration costs and the increasing difficulty of discovering economically viable deposits, places considerable pressure on the mining industry to improve exploration efficiency. Consequently, identifying favourable geological environments, reducing exploration uncertainty and prioritizing prospective targets have become central objectives of modern mineral exploration. These challenges have stimulated growing interest in systematic, data-driven approaches that integrate diverse geoscientific information to improve mineral targeting and support more informed exploration decisions.

In recent decades, geoscientists have attempted to integrate geological, geochemical, and geophysical evidence into spatial predictions of mineralization prospects (Carranza, 2009; Bonham-Carter et al., 1989). Such an objective is achieved through a layered and data-driven discriminative approach, that narrows down the geographical search space for mineral explorers. However, with the introduction of new geophysical and geochemical exploration methods over the past decades, the breadth and depth of exploration datasets has greatly increased. Therefore, modern data-driven approaches attempt to offer solutions for mineral exploration that use a heterogeneous set of predictor evidence (Nykänen et al., 2015; Li et al., 2020; Parsa et al., 2024; Bourdeau et al., 2026; Wang et al., 2026). Yet the usefulness of any supervised model is fundamentally constrained by the labels on which it is trained. In supervised mineral prospectivity mapping, positive samples are commonly defined by known deposits or occurrences, whereas negative samples are frequently generated from random or spatially distant locations presumed to be barren (Carranza, 2009). Recent work has shown that this convention is not a neutral preprocessing choice. For instance, class label representativeness can materially change both classification performance and spatial selectivity, and naive random negative sampling can introduce label crossover by assigning genuinely prospective but undiscovered locations to the negative class (Parsa and Cumani, 2025; Zhang et al., 2025). Consequently, the construction of geologically meaningful training labels is, itself, a central scientific problem in prospectivity mapping.

The difficulty is especially acute for negative labels. Recent studies have attempted to improve mineral prospectivity through geospatial dissimilarity, geological contrast, positive-unlabelled learning, and recursive annotation rather than treating arbitrary background locations as confirmed absences (Parsa and Cumani, 2025; Zhang et al., 2025). These approaches are important because without ground-truth verification, a location far from known mineralization does not necessarily point to the absence of mineralization (Zhang et al., 2025). However, for the exploration of massive sulfides, an even more operationally relevant negative can be defined at the scale of the exploration decision. At such a scale, it is a geophysical conductor picked up by a survey that was compelling enough to investigate, but was subsequently shown by drilling or geological interpretation not to contain significant levels of the sought mineralization. Therefore, such *hard negatives* directly sample the ambiguity faced by an explorer and are better aligned with the geophysical targeting problem than obviously nonconductive background geology. Their scarcity is not primarily geological, but informational. The evidence needed to verify survey observations is commonly buried in mineral assessment reports rather than stored in structured datasets (Holden et al., 2019).

An important precedent is Honarvar et al. (2006), who integrated apparent conductivity, magnetic field, MEGATEM X-coil decay constant, geology, and geochemistry using weights-of-evidence over a 10 × 20 km area near Kidd Creek, Ontario, Canada. Although this study retained spatial detail on a 5m modelling grid, its inferential target remained an area-based mineral-potential surface defined by spatial association with known Au and Cu-Zn occurrences, rather than the geological attributes of individual electromagnetic anomalies. Therefore, our study focuses on a different operational scale. The unit of inference is a local drillhole-centred neighbourhood. In massive sulfide exploration, geophysics-guided drillholes may intercept copper-enriched mineralization, barren sulfides, graphite, iron formation, and combinations thereof, whose geophysical responses, can overlap substantially (Nabighian, 1991; Shanks & Thurston, 2012).

Open source mineral assessment reports contain drill logs, lithological descriptions, assay tables, geophysical interpretations, and the rationale behind follow-up decisions, but their volume and unstructured form have historically limited systematic reuse. Holden et al. (2019) demonstrated this scale problem by applying automated text analysis to 25,419 exploration reports, while Qiu et al. (2020) showed that georeferenced geological knowledge can be extracted from unstructured reports into structured semantic representations. More recent work has extended geological natural-language processing toward prospectivity modelling, table understanding, and knowledge graphs (Parsa et al., 2026; Lawley et al., 2023; Dong et al., 2023; Qiu et al., 2024). Large language models further expand this opportunity because they can perform contextual information extraction and question answering over complex geological prose with minor task-specific supervision, although hallucination and domain-specialization remain important reliability concerns (Dimeski & Rahimi, 2022; Zhou & Li, 2025). This motivates a traceable use of large language models. Rather than asking a large language model to invent prospectivity from raw text, the model can organize report evidence into structured, source-citable drillhole records from which geologically defensible copper-assay-positive and documented false-conductor labels are assigned. A layered information extraction approach can be adopted to further elevate transparency and improve reproducibility.

This labelling problem is tightly coupled with the geophysics of massive sulfide exploration. Airborne time-domain electromagnetic methods are among the principal geophysical tools for massive-sulfide targeting because interconnected conductive sulfide minerals can produce a strong contrast with resistive volcanic host rocks (Mumin and Prikhodko, 2018; Núñez et al., 2023). Conductivity, however, is not a mineralogical identity. Most importantly for targeting massive sulfides, false conductors such as graphitic horizons, black shale, wet clay, barren pyrite-pyrrhotite zones, and subeconomic sulfide-enrich units can generate strong conductors that mimic, merge with, or mask an economic sulfide lens (Loukola-Ruskeeniemi et al., 2023; Mumin and Prikhodko, 2018; Núñez et al., 2023). This ambiguity is demonstrated directly by Loukola-Ruskeeniemi et al. (2023), who attempted to map graphite- and sulfide-enrich black shales across Finland using coupled airborne electromagnetics and magnetic patterns constrained by 319 samples from 102 drill cores. Their results linked electrical conductivity to graphite and sulfide abundance, while magnetic behaviour varied strongly with ferrimagnetic monoclinic pyrrhotite. Thus, a spatially coherent and strongly conductive response, even when accompanied by a magnetic anomaly, can reflect graphitic or sulfide-enriched metasedimentary units rather than an economic massive sulfide body, reemphasizing the value of treating such responses as meaningful hard negatives rather than generic background. For example at the Touro copper deposit, Northwest Spain, airborne electromagnetics was particularly effective partly because false conductors such as graphitic shales were limited (Núñez et al., 2023).

Magnetic data offers complementary but likewise non-unique information. Massive sulfide-related magnetic responses vary with the abundance and distribution of magnetite and pyrrhotite, with pyrrhotite capable of generating detectable magnetic anomalies, while hydrothermal alteration can destroy primary magnetite and create magnetic lows or spatially complex signatures (Honsho et al., 2016; Hu et al., 2023). Thus, neither conductivity nor magnetization alone maps uniquely to ore prospect. Their joint spatial expression is nevertheless informative because electromagnetic and magnetic measurements respond to different physical properties, and integrated interpretation can better constrain geological structure and target character than either dataset in isolation (Di Massa et al., 2018; Legault et al., 2015). Therefore, the exploration problem is not simply to detect conductive anomalies, but to assess whether copper-assay-positive settings can be distinguished from documented false-conductor false-conductor settings using their local geophysical footprints, including electromagnetic anomaly morphology, gradients and magnetic context.

Convolutional neural networks provide a natural framework for testing whether such spatial context contains reproducible discriminative information. Convolutional neural network-based mineral prospectivity mapping studies have shown that image patches can encode multiscale spatial relationships among predictor layers and can capture complex geospatial anomaly patterns associated with mineralization (Zhang et al., 2021; Yang et al., 2022; Li et al., 2023). Deep learning has also been applied directly to airborne electromagnetic data, principally to accelerate the non-unique inverse problem and reconstruct subsurface resistivity rather than to classify the mineralogical significance of individual exploration conductors (Wu et al., 2021; Wu et al., 2022).

This leaves a distinct anomaly-scale question:

*“Given labels that distinguish copper-enriched drillhole locations from geologically characterized false-conductor settings, can a spatial model learn differences in their co-registered electromagnetic, magnetic, and structural information that are useful for prospectivity assessment in massive sulfide exploration?”*

This question is addressed herein within a massive sulfide exploration setting through a linked text-to-geophysics workflow for the Abitibi district of the Province of Ontario, Canada. Copper mineralization in the Abitibi greenstone belt is associated with several genetic deposit models, including volcanogenic massive sulfide, magmatic Ni-Cu sulfide, and intrusion-related Cu-Au systems. Nevertheless, massive sulfide systems constitute the predominant hosts of economically significant copper mineralization in our study area, with porphyry-type copper deposits being comparatively rare and metallogenically subordinate (Crépon et al., 2024; Mathieu et al., 2020; Monecke et al., 2017). Therefore, given the particular regional metallogenic framework, copper enrichment in drillhole assays is adopted as an operational proxy for massive sulfide prospectivity assessment.

We use large language model-assisted extraction of Ontario mineral assessment reports to construct drillhole-level, source-citable evidence records and to identify both copper-assay-positive drillhole examples and documented false-conductor examples, with particular emphasis on graphitic and other false conductor outcomes. These labels are then paired with local airborne electromagnetic and magnetic raster neighbourhoods and used to train a deliberately compact convolutional neural network model, allowing the test to focus on whether spatial geophysical information is genuinely discriminative, while mitigating model over-corporatization. Therefore, the intended contribution is threefold: (i) to convert otherwise inaccessible report-scale geological evidence into verifiable labels; (ii) to replace convenient background negatives with exploration-relevant documented false-conductors and (iii) to test whether spatial morphologies of electromagnetic and magnetic responses can help distinguish copper-assay-positive drillhole settings from documented false-conductor settings, despite the inherent non-uniqueness of electromagnetic responses.

## 2. Ontario Drill Hole Database & Ontario Mineral Assessment Report System

Ontario maintains two closely linked public exploration repositories through the Ontario Geological Survey (OGS). The Ontario Assessment File Database (OAFD) and the Ontario Drill Hole Database (ODHD). Together they provide the documentary and spatial backbone for much of the historical mineral-exploration records in the province of Ontario. The OAFD is the primary archive of technical assessment work submissions. It contains reports and maps generated by mining companies and prospectors during more than 70 years of mineral exploration, with systematic government collection dating to the 1940s. The system arose from the requirement that holders of mining claims submit evidence of eligible exploration work in order to receive assessment work credit and maintain mining claims. Under the present Mining Act framework, assessment work reports include a technical report and the plans, maps and supporting material required by provincial technical standards (Ontario Geological Survey, 2026a; Ontario, 2018).

The resulting archive is unusually information-rich. Assessment files may contain geological mapping, geochemical sampling and assay tables, ground and airborne geophysics, trenching, drilling, down-hole surveys, interpretations, operational assessments, expert statements, maps and other technical results. For drilling, the submitted material can include collar location, hole identifier, azimuth and dip, depth, overburden, geological logs, mineralization and alteration descriptions, sample intervals and assay results. OAFD metadata records the geographic location, property ownership, work type and commodities sought, and links records to the scanned or digital report held in GeologyOntario. Property extents are also digitized as polygons on a provincial base map. Records can be searched by identifiers, township/NTS area, claim holder, author and related attributes. The Ontario catalogue lists OAFD as a monthly updated dataset (Ontario Geological Survey, 2026a; Ontario Data Catalogue, 2026a).

The ODHD is a derived drillhole index compiled principally from these assessment files rather than an independent drilling program. At the time of writing, the provincial catalogue reports over 164,000 percussion, overburden, sonic and diamond-drillholes. Each record can include collar location, company and company hole number, hole type, orientation, total depth and overburden depth. It also flags the presence of assay results above database cut-off values for Au, Ag, Cu, Zn, Ni elements, though this is only available for 28% of the drillholes. Crucially, the originating assessment file number is retained, allowing an ODHD collar to be traced back to the full OAFD report and its logs, tables, maps and geological interpretation. This becomes crucial when we verify individual drillhole lithology and geophysical information from assessment reports. ODHD can be searched by drillhole identifier, company, hole type, element, year, NTS sheet and township. OGS states that drillhole information is compiled from assessment files on a continuing basis.

For this study, the two systems are therefore complementary. ODHD provides standardized geolocation of drillhole collars, whereas OAFD supplies the much richer, largely unstructured evidence needed to interpret what each hole encountered and why it was drilled. Their principal limitation is heterogeneity. Reports span many decades, operators, coordinate conventions, logging practices and analytical standards, and drilling capabilities. Consequently, the databases are exceptionally valuable historical evidence sources, but individual records require source-level verification before being treated as geological labels (Ontario Geological Survey, 2026a).

## 3. Geoscientific Data Features

Electromagnetic surveying has historically been a principal discovery vehicle for copper-bearing massive sulfide deposits in Canada, particularly in regions where bedrock is concealed by overburden. Early successes include the discovery of the Heath Steele deposit in New Brunswick (Fountain, 1998) and massive sulfide mineralization in the Matagami district of Quebec (Jenney, 1961). More recently, the discovery of the deeply buried Lalor deposit in Manitoba through ground time-domain electromagnetic surveying has reaffirmed the importance of these methods (Legault et al., 2015). This established role of electromagnetics in Canadian massive sulfide exploration provides the physical and operational basis for our choice of primary geophysical predictor feature.

The model input feature layers comprise four complementary geoscientific quantities: total magnetic field, magnetic total horizontal gradient (THG), the vertical-component electromagnetic decay exponent, and distance to the nearest mapped fault line. The magnetic and electromagnetic observations were acquired concurrently during fixed-wing airborne electromagnetic campaigns, preserving their common flight geometry and spatial registration, whereas fault distance supplies an independent measure of structural context. The airborne data were acquired in separate campaigns using the same surveying system, sharing similar-to-identical system configuration, acquisition geometry, transmitter moment, waveform timing and receiver sampling.

### 3.1 Effective decay exponent of the electromagnetic response

In time domain airborne electromagnetic surveying, a changing transmitter current induces eddy currents in the subsurface. After the transmitter is turned off, these currents diffuse away, producing a transient secondary magnetic field in the subsurface. The receivers measure a voltage proportional to the time derivative of the secondary magnetic field, commonly reported in successive time gates. Its variation over time constitutes the electromagnetic decay curve. Decay amplitude and the spatial characteristics of the decay curve are routinely used to recognize conductive targets and constrain their depth, geometry and conductance. One way to characterize the electromagnetic decay curve is through a decay exponent, $p$. This parameter is defined by fitting an effective power law to the magnitude of the vertical component of the secondary magnetic field time derivative,

$$\left|\frac{dB_z}{dt}\right| = A\left(\frac{t}{t_0}\right)^{-p}, \tag{1}$$

where $t_0$ is a reference delay, $A$ is the corresponding response amplitude and $p$, a positive number, is dimensionless. Nabighian demonstrated that an idealized transmitter loop over an infinite and homogeneous conductive half space produces a late-time response characterized by $p = \frac{5}{2}$ (Nabighian, 1979; Everett, 2009). The adoption of the decay exponent over the conventional vertical-component decay time constant is motivated by the particular discrimination problem addressed in our study. Although the exponential decay constant is widely utilized as an indicator of relative conductor strength, both copper-bearing sulfide bodies and geological false conductors can exhibit persistent electromagnetic responses. The decay exponent representation offers an alternative parametrization with a dimensionless exponent and an analytically established reference value for the late-time voltage response over a homogeneous conductive half-space. Departures from this reference have been investigated as indicators of subsurface geoelectrical heterogeneity (Everett, 2009; Wu et al., 2019), while equivalent approaches to the decay exponent parametrization have demonstrated practical utility in sulfide conductor identification and the discrimination of superparamagnetic responses in airborne electromagnetic surveys (Choudhury, 1982; Kratzer et al., 2013). Independently estimating $p$ also provides greater control over time-gate selection, signal admissibility and consistency of feature construction across survey campaigns, rather than relying on contractor-derived decay constants (see section 4.2.2 for relevant details). Therefore, we adopt the decay exponent as an effective descriptor of electromagnetic decay behaviour and investigate its local spatial morphology as a predictive feature, without assuming a unique relationship with conductor geometry, mineralogy or copper concentration.

### 3.2 Airborne Electromagnetic survey campaigns

The airborne electromagnetic data used in this study originate from four MEGATEM II surveys of the Ontario Abitibi region: Kamiskotia (GDS1042), Halliday Dome (GDS1043), Kidd–Munro/Blake River (GDS1044), and Bartlett Dome (GDS1057). The first three surveys were acquired in 2003 under the Discover Abitibi initiative. Bartlett Dome was surveyed in 2006 for the Geological Survey of Canada. All deployed Fugro's fixed-wing MEGATEM II time-domain electromagnetic and magnetic system. Their acquisition specifications are summarized in Table 1. Fig-1 illustrates the spatial coverage of these four surveys, overlaid onto the regional bedrock geology.

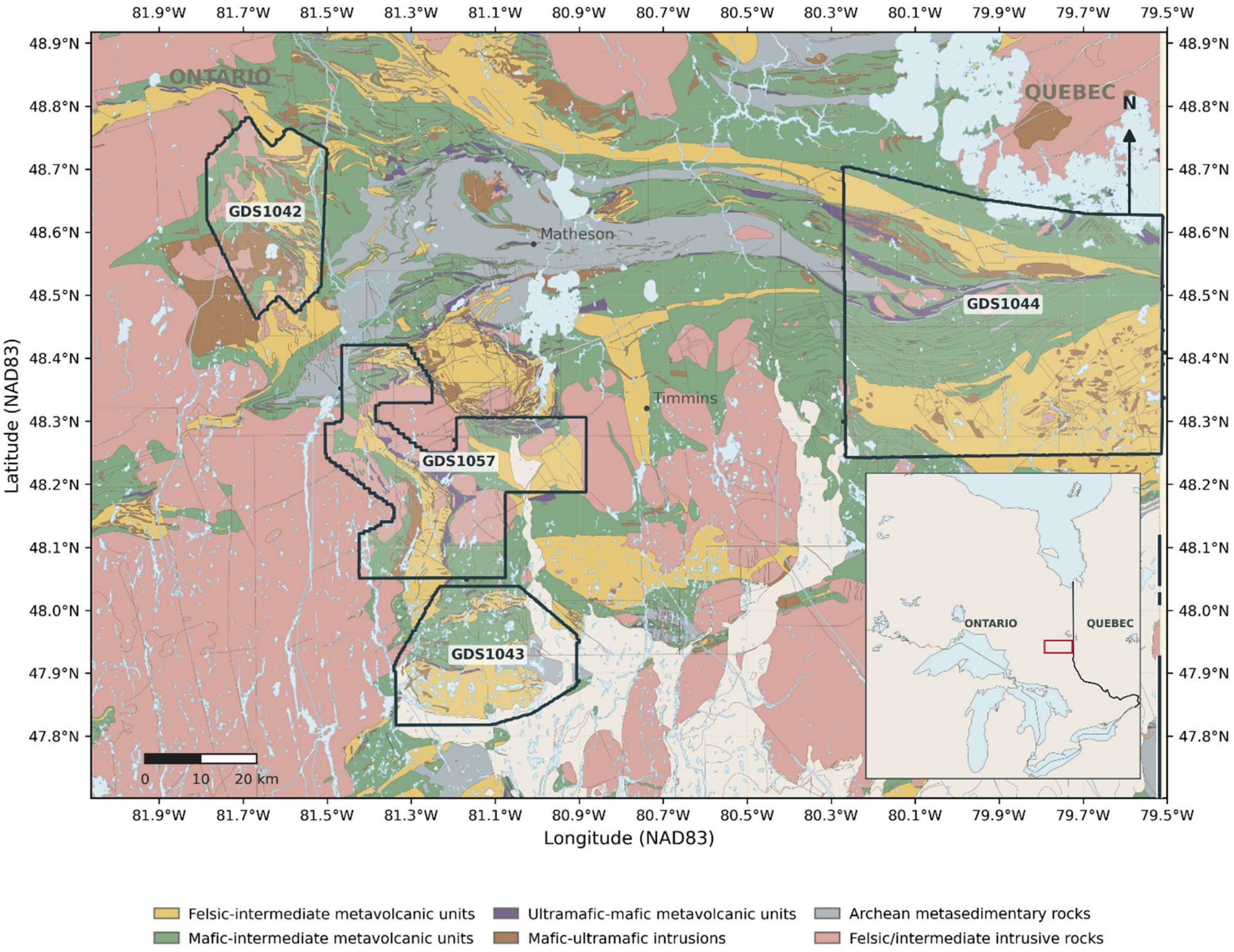

**Fig-1:** Electromagnetic survey coverage of GDS1042-44 and GDS1057 in the context of local bedrock geology (Ayer and Chartrand, 2011).

The electromagnetic profiles underwent system-lag adjustment, channel-wise drift and baseline correction using high-altitude reference segments, removal of impulsive atmospheric events and anomalous decays, short median filtering, and adaptive low-pass filtering. Filtering was intentionally weakest over anomaly peaks and stronger over resistive background. Related MEGATEM survey data have been used for massive sulfide-oriented conductor interpretation in the past (Claprood et al., 2008).

### 3.3 Fault line dataset

The structural geological data used in this study were obtained from the OGS Miscellaneous Release Data 282 (MRD282), titled Geological Compilation of the Abitibi Greenstone Belt (Ayer and Chartrand, 2011). This regional geological compilation, published at a scale of 1:250,000, provides spatially referenced geological and structural information across the Abitibi greenstone belt in northeastern Ontario and northwestern Quebec. The dataset includes mapped faults, geological contacts, lithological boundaries, and associated geological units. The mapped fault network from this compilation serves as the source of structural information used in our study.

# 4. Methodology

## 4.1 Label Extraction Methodology

### *4.1.1 Drillhole Label Extraction*

Ontario mineral assessment reports are publicly available records of mineral exploration, drilling, and geoscientific survey activities conducted across the province. These reports contain the textual information required to characterize drillholes from geological, geochemical, and geophysical perspectives. The OGS provides links to these documents together with associated metadata, including the NAD83 location of the reported exploration activity, which enables the reports to be screened spatially. Drillhole geolocation, however, requires finer spatial information. For this purpose, we use the ODHD which provides drillhole-specific location data. The complete drillhole-label extraction sequence is summarized in Fig. 2.

Rather than relying on a one-shot extraction, we use a layered label extraction workflow in which each stage incrementally refines the information passed to the next. The output of every stage is preserved, improving the reliability and reproducibility of the overall workflow. First, assessment reports relevant to the Ontario portion of the Abitibi district are collected in PDF format. These reports contain a mixture of prose, tables, large assay records, diagrams, and figures. The present study uses only their textual and tabular content for label extraction. The reports are partitioned into text, table, and figure chunks using the Docling Python package (Auer et al., 2024). Text and table chunks are retained in separate text documents, whereas figure chunks are excluded from the labelling workflow.

Assessment report text commonly includes substantial material that is not geoscientifically relevant to the labelling task, including page and layout metadata, engineering agreement statements, instrumentation records, and legal statements. The chunking process itself can also generate numerous fragmented elements, such as figure captions, footnotes, and title text. To improve the clarity of the retained text and reduce computational demand in subsequent stages, a lightweight large language model is used to screen individual text chunks for geoscientific relevance. We use the open-weight Llama 3.1-8B model (Meta, 2024), which can be run on a personal computer. Each chunk is supplied together with the report heading under which it occurs to provide additional context. The model is asked whether the chunk: (1) mentions massive sulfide, copper mineralization, or a massive sulfide-related copper occurrence; (2) explicitly discusses a geochemical assay or its results; (3) refers to diamond drilling or core logging for mineral exploration; or (4) contains a geoscientist’s verdict or recommendation concerning mineral occurrence. A chunk is retained if any one of these four conditions is satisfied. Together with the initial chunking step, this filtering reduces the data volume by more than 38%. The retained chunks are then reassembled chronologically into a new text file, with their respective section title tagged to preserve context.

Tabular content presents a different challenge because it combines semantic information with table structure. Such structure is itself important and cannot be filtered in the same manner as prose, while tables also account for a substantial share of the raw report content. We generate concise, contextualized table interpretations, termed table evidence cards for tables with copper-related observations. Because this task is more complex, it is performed using a more capable large language model with a larger context window and greater processing capacity: GPT-5-Luna, a closed-source model developed by OpenAI (the complete prompt is provided in Appendix A). The model is supplied with the general context of the assessment report and asked to generate an evidence block for each table. Each block records: (1) relevance; (2) drillhole names mentioned in the table (if any), supported by a report-specific drillhole-name list provided in the prompt; (3) table-content type; (4) structural integrity, including continuity of headers; (5) hole-specific lithological or geological descriptions; and (6) Cu assay values and measurement units, where present. These evidence cards can be reused during subsequent drillhole-labelling iterations, avoiding repeated processing and digestion of large tables. They are particularly valuable for drillhole section tables because they jointly preserve information on intercepted lithologies and drillhole identity.

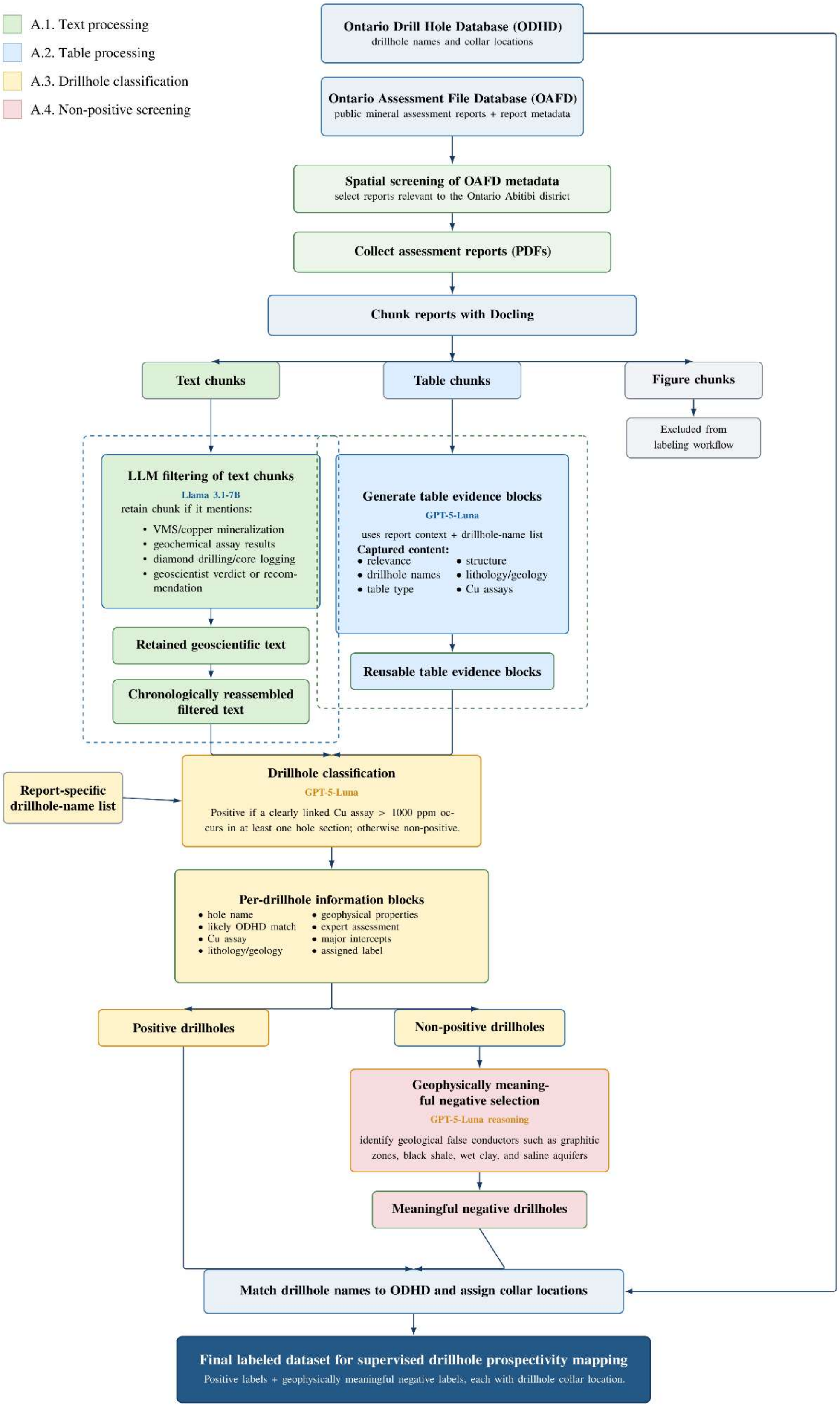

**Fig-2:** Drillhole-label extraction workflow. Explanation of each step of the workflow is provided in Appendix-A.

The labelling criterion is deliberately simple and practical. Prospectivity is defined using a single key condition: a drillhole must be associated with an unambiguous, clearly linked copper assay exceeding 1000 ppm in at least one section of the hole, an amount close to 25 times the background level in Abitibi. The average background copper value in Abitibi is often reported between 10 and 70 ppm (Pham & Moors, 1990; Hillary & Grunsky, 2010). Note that this requirement does not directly discriminate for sulfide abundance, massive versus disseminated texture or the genetic origin of the ore. Drillholes that do not satisfy this condition are labelled as non-positive. A negative designation is not assigned at this stage because non-positive cases are highly heterogeneous. For the present objective of constructing geophysically meaningful negative labels for massive sulfide-related conductor classification, a merely barren or distant-from copper-enriched drillhole is not sufficient. Such an approach differs from many machine learning-driven mineral prospectivity mapping studies, in which negative labels are represented by random samples from barren areas or by locations spatially separated from known mineral deposits (Zuo and Wang, 2020; Xiong and Zuo, 2021; Behnia et al., 2023).

After table processing, the filtered text, table evidence cards, and a suggestive list of relevant drillhole names from the assessment report are bundled as three separate text files. GPT-5-Luna is then provided with this file bundle and prompted to classify each drillhole in the supplied list as copper-assay-positive or non-positively labelled (the complete prompt is provided in Appendix A). The model produces an information block for every drillhole in each assessment report. Each block contains: (1) the hole name reported in the assessment file; (2) the likely corresponding ODHD drillhole name, allowing for minor naming differences; (3) copper concentration from the associated assay; (4) lithology and visible geology; (5) geophysical properties of the hole; (6) expert assessment or conclusive discussion concerning the hole; (7) major drill intercepts; and (8) the assigned drillhole label. The large language model is explicitly instructed not to introduce information beyond the supplied assessment report text and table content, and not to infer prospectivity from sentiment alone (see Appendix A).

Finally, a further GPT-5-Luna reasoning step is applied to the non-assay-positive drillhole information blocks to separate geophysically meaningful negative labels from the broader set of non-positive holes. The model is instructed to identify lithological descriptions, comments, expert statements, or exploration decisions that indicate significant geological false conductors in the context of massive sulfide exploration, including graphitic horizons of different types, black shale, wet clay, and saline aquifers. The model is additionally instructed to only accept drillholes which have no above 1000 ppm elemental copper assay concentrations under any section of the drill log. This thresholding does not fully eliminate the likelihood for observing copper mineralization below the threshold, however, it acts as a strict criterion for reliably marking copper-enriched occurrences.

Once information cards have been obtained for copper-assay-positive drillholes and geophysically meaningful false-conductor-intercepting drillholes, collar locations are assigned by matching drillhole names reported in the assessment documents to drillhole names in the ODHD. This final matching step produces the labels used for supervised drillhole prospectivity in Ontario’s Abitibi district.

## 4.2 Predictive model, training and validation strategies

### *4.2.1 Choice of Predictive Model – Why Convolutional Neural Networks?*

Many mineral prospectivity mapping workflows classify individual map cells from vectors of geological, geochemical, and geophysical attributes. Although effective for regional screening, this tabular representation suppresses local spatial information that is central to near-surface geophysics (Dong & Zhang, 2024; Wang et al., 2026). In the present drillhole-centred problem, prospective and non-prospective settings may differ not only in anomaly amplitude, but also in geometry, continuity, gradients, asymmetry, and the spatial relationships among neighbouring responses (Honsho et al., 2016; Hu et al., 2023; Mumin and Prikhodko, 2018). Therefore, the model must evaluate a local geophysical context rather than a single point value. This is particularly important because the project treats massive sulfide exploration as a local drillhole-centred problem at a scale of a few hundred metres, rather than as conventional regional prospectivity.

A convolutional neural network is well suited to this representation because shared convolutional filters learn spatial features directly from aligned raster channels rather than relying on pre-engineered scalar summaries (LeCun et al., 2015). Convolutional neural network representations have also been applied in mineral prospectivity and geochemical anomaly modelling, demonstrating that spatial morphology can be informative in exploration problems (Kimiaghalam et al., 2025; Li et al., 2020; McMillan et al., 2021). We attempted hand-engineered descriptors such as anomaly intensity, peak positions, spatial spread, and magnetic association. Those experiments supported the broader conclusion that morphology matters, but they also motivated adoption of a convolutional neural network so that informative spatial patterns could be learned directly from the co-registered rasters rather than reduced to a manually selected descriptor set.

The spatial nature of convolutional neural networks is particularly important for three reasons. First, a drill collar need not overlie the strongest portion of a conductor intersected at depth. Conductor dip, geometry, drilling direction, and survey footprint can create a lateral offset between the collar and the surface anomaly. Second, maxima in different geophysical channels need not coincide. A magnetic maximum may be displaced from the strongest electromagnetic decay response, while that relative offset may itself be informative. Third, the input rasters exhibit substantial morphological diversity, including compact, elongated, asymmetric, and multi-peaked responses. A convolutional neural network can learn these local patterns jointly across channels, making it especially appropriate for integrating electromagnetic, magnetic, and geostructural rasters in a single predictive model.

The convolutional neural network architecture and associated model design choices are summarized in Table 2. The model was deliberately kept compact because the dataset contains hundreds rather than tens of thousands of examples. The complete reference model contains 35,045 trainable parameters. No batch normalization, dropout, residual blocks, attention mechanisms, or pretrained backbone is used for the sake of simplicity and explainability. Likewise, no arbitrary rotations or flips are applied because geographic orientation, magnetic-gradient structure, and survey geometry can carry physical meaning. The compact network is illustrated schematically in Fig-3.

#### *4.2.2 Feature preprocessing*

The four input features are the vertical-component electromagnetic decay exponent $p$, total magnetic field, magnetic total horizontal gradient (THG), and Euclidean distance to the nearest mapped fault. Each drillhole is represented by a co-registered $41 \times 41$ raster stack covering a 1 km square at 25 m spacing, so the collar lies at the center of a 500 m local context in every direction. Data from each electromagnetic decay gate is spatially interpolated using minimum curvature surface interpolation (Briggs, 1974), over a co-centric 3km × 3km crop, and then cropped back to our original 1km × 1km dimensions. This considerably suppresses the edge effects involved with interpolation. This procedure is repeated for all 15 off-time gate amplitude data.

The electromagnetic decay exponent $p$, is subsequently calculated for each pixel of a raster. Interpretation of the exponent is sensitive to acquisition and data quality. At weak amplitudes, late gates approach the noise floor, so apparent flattening, erratic upward excursions or a small $p$ value may reflect insufficient signal rather than slow geological decay. Polarity reversals (i.e. current in the receiver loop switching direction) invalidate single powerlaw decay assumption. Fitting absolute magnitudes across a reversal can obscure distinct physical components. Such reversals may arise from noise or genuine induced polarization effects or complex conductivity contrasts across the conductor body (Zeng et al., 2019). The $p$ of each pixel is checked for monotonicity (no reversion greater than 1% of the initial amplitude allowed), polarity reversal and noise level. In some cases, a few pixels may remain inadmissible for the calculation of $p$. This is because (i) few admissible decay time gates remain for that pixel (five gates or less), (ii) calculated $p$ is unphysical or (iii) major polarity reversal is observed in the decay curve of that pixel. In such a case, we utilize local interpolation methods to impute these pixels with admissible exponent values using the approach described in Kimiaghalam et al., (2026) for interpolating raster data.

Feature normalization is deliberately feature dependent. For $p$, finite pixels are standardized independently within each crop using its own mean and standard deviation of that crop. This procedure extracts the morphology of $p$. In the context of our study, morphology denotes the spatial form of a geophysical response, including anomaly shape, elongation, orientation, continuity, gradients and relative peak positions, rather than the absolute magnitude of individual raster values. For the remaining channels, magnetic field, THG, and fault distance are standardized using statistics estimated only from finite pixels in the training partition for the current split. The same training-derived means and standard deviations are then applied unchanged to validation examples. Therefore, validation pixels never contribute to the scaling of these features. In standardized space, this corresponds to mean imputation using either the individual-crop mean for $p$ or the training-fold mean for the other channels.

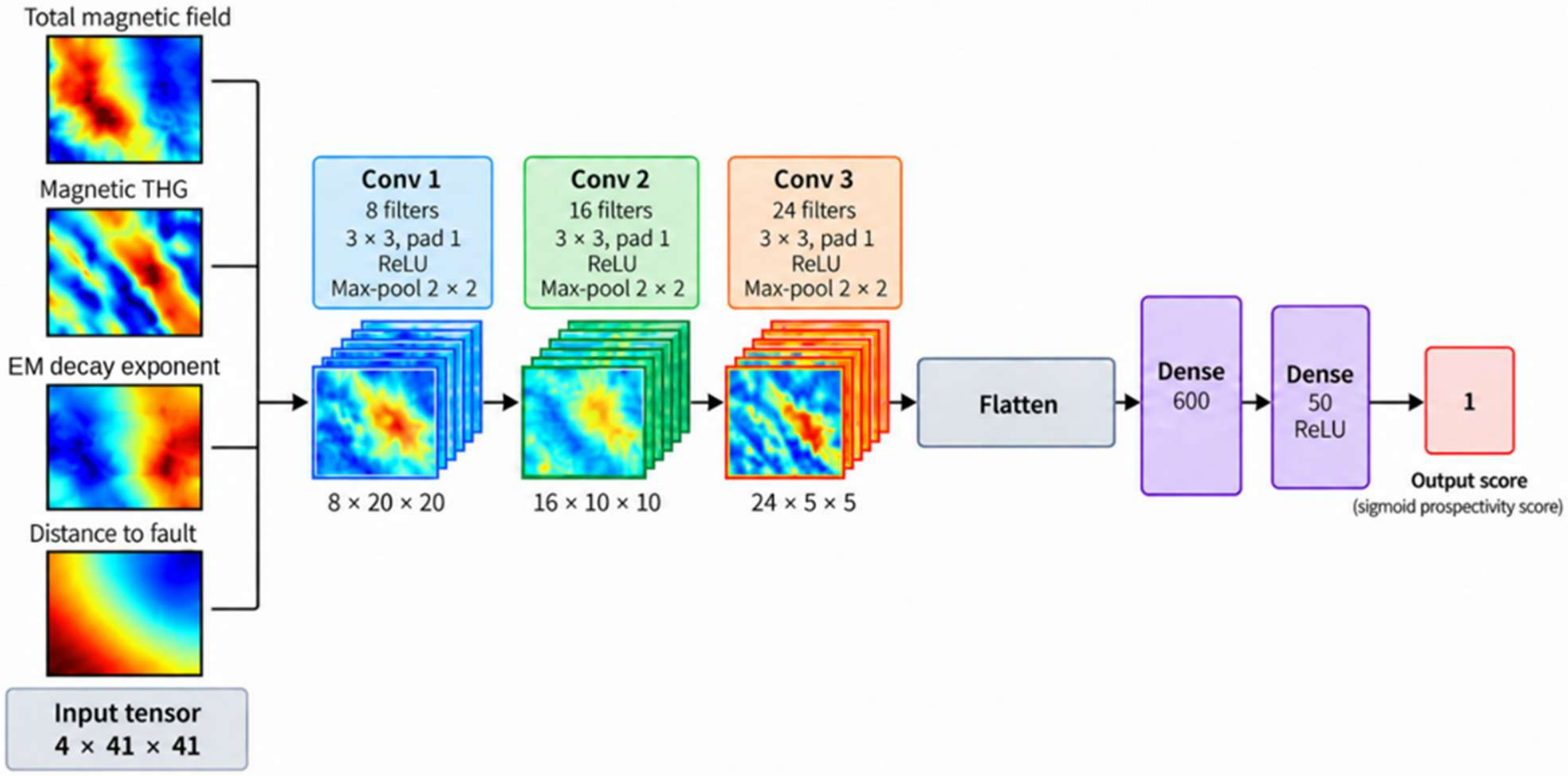

**Fig-3:** Schematic representation of the compact convolutional neural network used to integrate our four co-registered raster channels.

### *4.2.3 Training-validation methodological choices*

Spatial grouping is required because the drillholes are clustered and every example contains a 1 km raster centred on the collar. Therefore, nearby holes can share part of the same conductor, magnetic anomaly, fault geometry, or raster footprint. An ordinary random split could place highly related examples on both sides of the train-validation boundary and yield an optimistic performance estimate. Projected collar coordinates are therefore grouped using Density-Based Spatial Clustering of Applications with Noise (DBSCAN; Ester et al., 1996), with a 400 m neighbourhood radius and a minimum cluster membership of one drillhole. Under this configuration, the grouping is transitive: if hole A lies within 400 m of B and B lies within 400 m of C, all three remain in the same spatial group even if A and C are more than 400 m apart. This connected-group rule prevents chains of closely spaced historical drilling from being split across training and validation partitions.

The connected spatial groups are partitioned using five-fold stratified group cross-validation. Group assignment is shuffled reproducibly using a fixed random seed, while the splitting procedure attempts to preserve the overall class proportion and never divides a connected DBSCAN group between training and validation. In each rotation, one fold of complete spatial groups is held out for validation and the remaining four folds are used for training. After five rotations, every example has served as validation exactly once. The 400 m rule is defined on drillhole centers and is intended to control near-hole dependence rather than guarantee non-overlap of the 1 km raster windows. In our study, the Receiver Operating Characteristic - Area Under the Curve (ROC-AUC) is the primary discrimination metric (Nykänen et al., 2015) and average precision is reported as a complementary measure.

**Table 1:** Airborne Time-Domain Electromagnetic survey configuration details.

| Parameter | GDS1042 | GDS1043 | GDS1044 | GDS1057 |
|---|---|---|---|---|
| Survey platform | MEGATEM II multicoil | MEGATEM II multicoil | MEGATEM II multicoil | MEGATEM II multicoil |
| Flight-line spacing (m) | 150 | 150 | 150 | 200 |
| Terrain clearance (m) | 70 | 70 | 70 | 60 |
| Aircraft type | De Havilland DHC-7EM (Dash-7) | De Havilland DHC-7EM (Dash-7) | De Havilland DHC-7EM (Dash-7) | De Havilland DHC-7EM (Dash-7) |
| Survey speed (m/s) | 65 | 65 | 65 | 70 |
| Transmitter-loop vertical-axis area ($m^2$) | 406 | 406 | 406 | 406 |
| Transmitter-loop number of turns | 5 | 5 | 5 | 6 |
| Transmitter-loop height above ground (m) | 120 | 120 | 120 | 120 |
| Transmitter-loop dipole moment ($A\ m^2$) | $1.44 \times 10^6$ | $1.44 \times 10^6$ | $1.44 \times 10^6$ | $1.53 \times 10^6$ |
| Vertical ($\hat{z}$) receiver-loop recording rate (samples/s) | 4 | 4 | 4 | 4 |
| Receiver-loop off-time channels | 15 | 15 | 15 | 15 |
| Receiver-loop height above ground (m) | 70 | 70 | 70 | 60 |
| Transmitter–receiver loop separation (m) | 128 | 128 | 128 | 130 |
| Base frequency (Hz) | 90 | 90 | 90 | 90 |
| Transmitter-loop pulse width (μs) | 2280 | 2280 | 2280 | 2287 |
| Transmitter-loop pulse delay (μs) | 100 | 100 | 100 | 100 |
| Transmitter-loop total off-time (μs) | 3175 | 3175 | 3175 | 3168 |

**Table 2:** Canonical CNN architecture and associated model design choices.

**(a) Network architecture**

| Stage | Operation | Output shape | Activation / pooling | Parameters |
|---|---|---|---|---|
| Input | Four raster channels | $4 \times 41 \times 41$ | – | 0 |
| Block 1 | Conv $4 \rightarrow 8$, $3 \times 3$ | $8 \times 20 \times 20$ | ReLU, max-pool 2 | 296 |
| Block 2 | Conv $8 \rightarrow 16$, $3 \times 3$ | $16 \times 10 \times 10$ | ReLU, max-pool 2 | 1,168 |
| Block 3 | Conv $16 \rightarrow 24$, $3 \times 3$ | $24 \times 5 \times 5$ | ReLU, max-pool 2 | 3,480 |
| Flatten | – | 600 | – | 0 |
| Dense | Linear $600 \rightarrow 50$ | 50 | ReLU | 30,050 |
| Output | Linear $50 \rightarrow 1$ | 1 logit | Sigmoid for score | 51 |
| **Total** | **Trainable parameters** | **35,045** | **–** | **35,045** |

**(b) Training and architectural constraints**

| Choice | Canonical setting |
|---|---|
| Loss | Binary cross-entropy with logits |
| Optimizer | Adam, learning rate $10^{-3}$ |
| Batch size | 96 |
| Duration | 30 epochs; no early stopping |
| Regularization | No explicit weight decay, dropout, or batch normalization |
| Architecture | No residual, attention, or pretrained backbone |
| Augmentation | No rotations or flips |
| Output | Single logit → sigmoid score |

Within each fold, 50 independently initialized models are trained using different seeds. Network initialization and shuffled minibatch order are stochastic, whereas fold membership and preprocessing are fixed. For each validation drillhole, the 50 sigmoid scores are averaged in probability space to obtain a collective ensemble score. The primary fold-level ROC-AUC is calculated from these averaged scores rather than by averaging 50 individual AUC values, because AUC is nonlinear in score ordering. After all five rotations are complete, the fold-specific ensemble predictions are concatenated into a complete out-of-fold prediction vector. Consequently, every drillhole receives its final validation score only from models that did not train on its spatial group. Each network terminates in a single unconstrained scalar output, or logit, denoted $z$. For the observed binary label $y \in \{0,1\}$, training minimizes the binary cross-entropy loss. The loss contrasts the model output with the observed class label through the sigmoid-transformed score. The sigmoid transformation is then applied to the trained model output when a continuous prospectivity score is required for ranking drillholes/anomalies or ensembling.

Additional diagnostics are used to test whether apparent performance could arise from spatial dependence, or label leakage rather than drillhole-scale geophysics. These include bootstrap resampling of complete spatial groups and global label shuffling controls.

# 5. Results

## 5.1 Label Extraction Results

### *5.1.1 Extracted drillhole labels*

The drillhole-label extraction workflow was applied to 1543 mineral assessment reports. Across the report-level extraction outputs, 10773 distinct drillholes were identified after removal of a duplicated entry and outputs in which no drillhole name was recoverable. Of these, 232 drillholes satisfied the positive-label criteria, whereas 10541 were recorded as non-positive.

Screening of the non-positive population identified 811 drillholes (7.52% of all drillholes) for which the assessment report contained false conductor information that could be associated with the individual hole. The evidence most commonly described conductive responses related to graphitic or carbonaceous lithologies and conductive sedimentary units, together with other non-target conductive geological materials. These 811 records formed the candidate pool for false-conductor label selection.

The candidate pool was then reduced substantially by reviewing the traceability of the extracted evidence. Candidates were retained only where the interpretation of the conductive source could be tied to the named drillhole itself and where the report provided enough geological context to support that interpretation. Records were removed when the conductor explanation applied only generally to the property or survey area, when several drillholes or anomalies were discussed together without a defensible one-to-one association, when the source of conductivity remained unresolved, or when the extracted text indicated only an unsuccessful drilling result without identifying the material responsible for the electromagnetic response. Cases with ambiguous drillhole naming or insufficient information to connect the interpretation back to a unique provincial drillhole record were likewise excluded during reconciliation. Thus, the reduction from 811 candidates was driven principally by evidence traceability and drillhole-level specificity rather than by the mere absence of mineralization. Following this screening and reconciliation, the retained false conductor records were combined with additional graphitic false conductor cases identified through the same hole-specific evidence requirements.

Examples from the report extractions illustrate how this screening operated in practice. In one case, a hole was drilled specifically to test an electromagnetic conductor and intersected pyrite-graphite argillite containing approximately 10-15% disseminated pyrite. The report explicitly identified this unit as the source of the conductor. Although anomalous Cu values of up to 773 ppm were reported, no above-threshold intersection was identified, and the geological origin of the electromagnetic response could be traced directly to the graphitic unit. In contrast, some holes intersected graphitic-pyritic sedimentary horizons within a conductive corridor, but the same report also described strong silicification and sericitization, abundant pyrite, and rare chalcopyrite. These cases were not retained simply because graphite was present. Where potentially prospective sulfide or alteration evidence remained and the supporting observations were only program-wide or incompletely linked to a particular hole, the candidate was excluded from the final documented false-conductor label set.

The resulting labelled dataset contained 373 georeferenced drillholes, comprising 232 copper-assay-positive and 141 documented false-conductor examples. All retained labels were matched to the Ontario provincial drillhole database using the assessment file identifier together with the company drillhole name, allowing geographic coordinates to be assigned for subsequent raster extraction and model development. The spatial distribution of the two classes across the Ontario portion of the Abitibi region is shown in Fig-4.

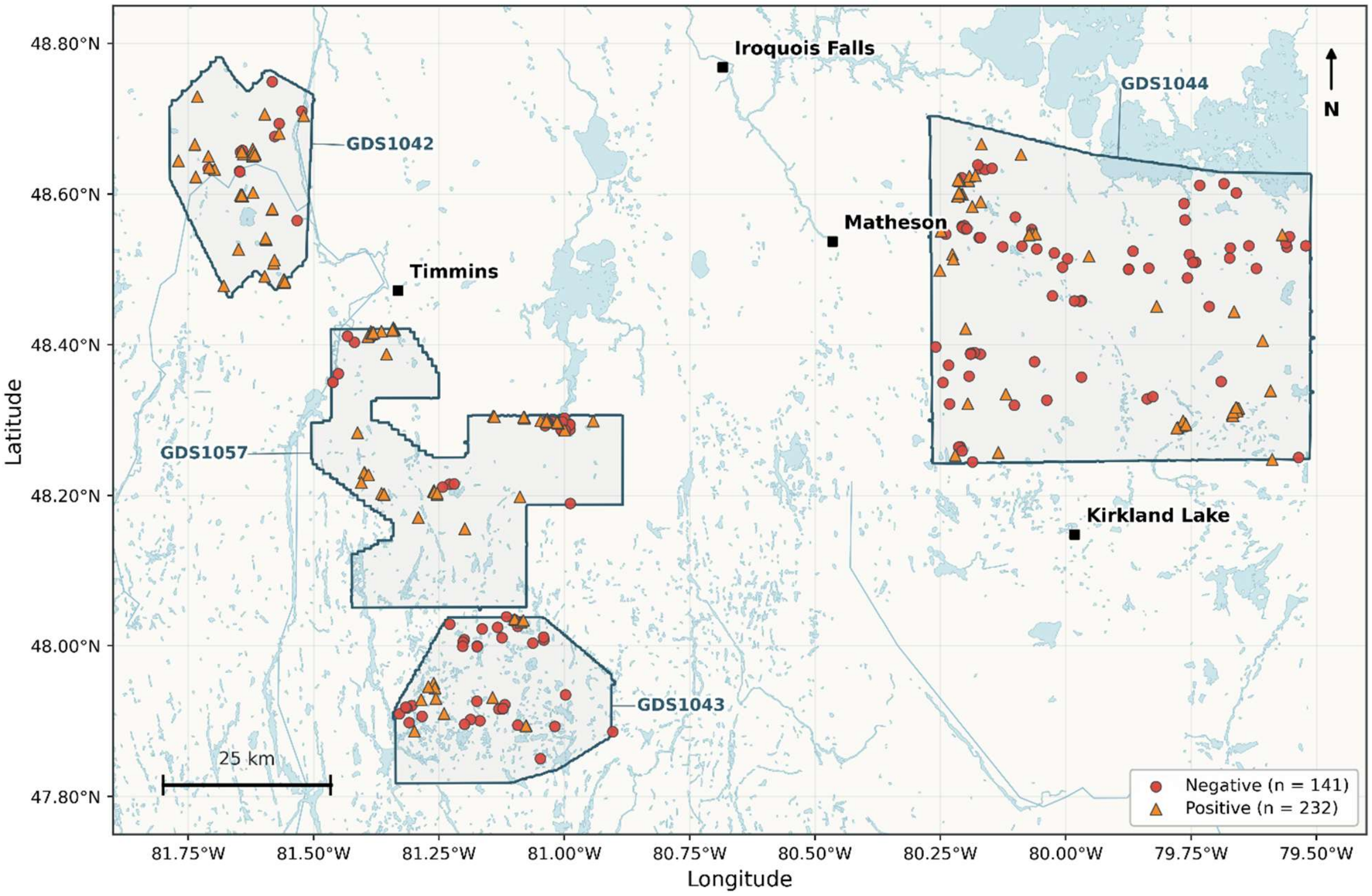

**Fig-4:** Spatial distribution of the copper-assay-positive and false-conductor drillhole labels across the four airborne electromagnetic surveys.

The spatial correspondence between geologically verified drillhole labels and airborne electromagnetic responses can be examined in Fig-5. This figure illustrates that there is no unique correspondence between the fitted electromagnetic decay exponent and drillhole label type. Consequently, drillholes intersecting copper mineralization may be associated with slightly elevated ($\boldsymbol{p > 2.5}$) decay exponents. These observations reinforce the rationale for adopting a multivariate geophysical predictor set that integrates electromagnetic decay behaviour with complementary magnetic and structural information in the context of mineral prospectivity.

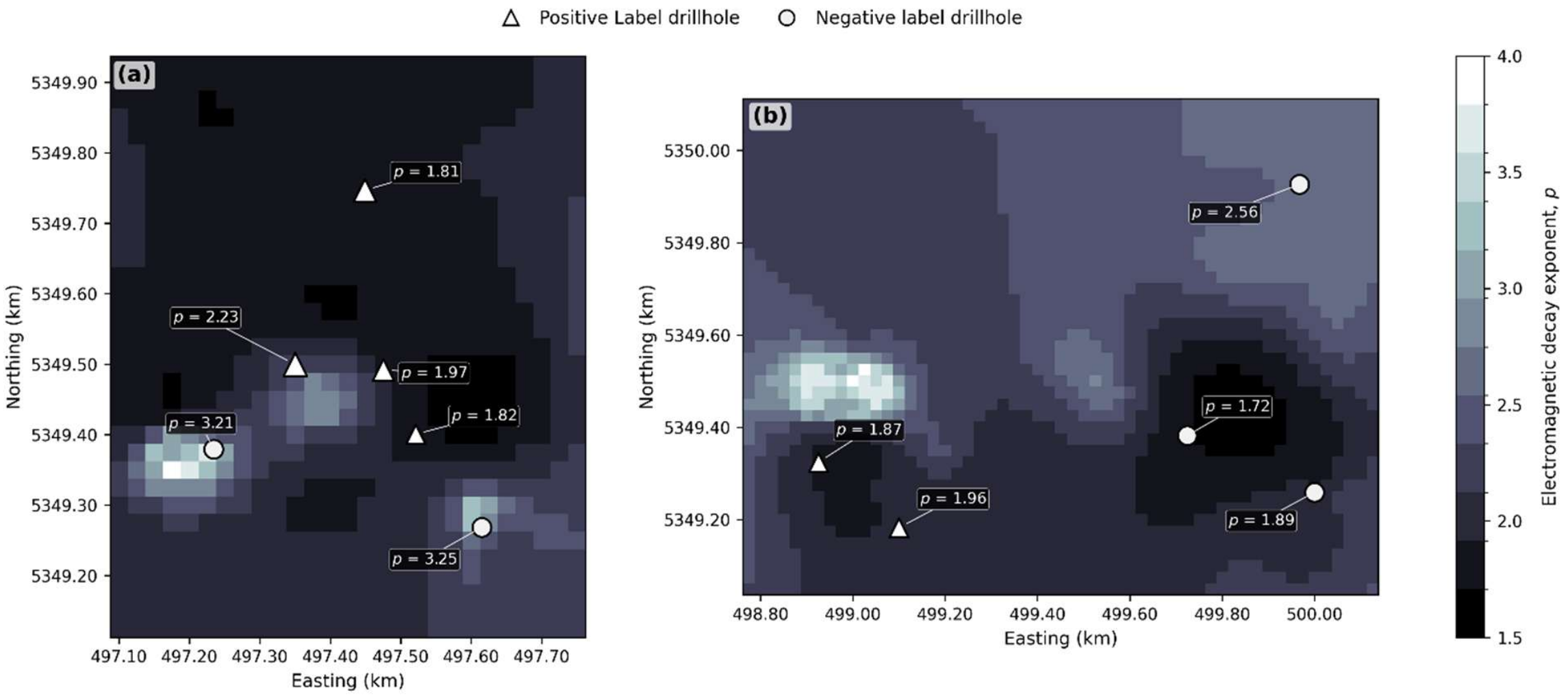

**Fig-5:** Spatial distribution of electromagnetic decay exponent and drillhole labels in two representative regions. (a) clear separation between positive and negative labels; (b) overlapping decay characteristics, illustrating the non-uniqueness of electromagnetic responses to mineralization.

## 5.2 Model Training and Validation Results

The final convolutional neural network model was evaluated on 373 survey-associated drillhole examples (232 copper-assay-positive and 141 documented false-conductor examples). Before any train-validation split, collar coordinates within 400 m were joined into DBSCAN-connected components, producing 202 spatial groups. Complete groups were then assigned to five stratified folds, so each drillhole was predicted exactly once by models that had not seen its spatial group. Fifty independently initialized models were trained per fold, and their prospectivity scores were averaged before the five held-out partitions were concatenated.

Since drillholes are often geographically close to one another, frequently separated by only a few hundred metres, we performed a tensor cross-correlation experiment to assess feature similarity between training and validation examples. Correlations were calculated as absolute Pearson coefficients in the native drillhole-centred $41 \times 41$ image coordinates presented to the convolutional neural network, avoiding artificially elevated similarities that can result when geospatially realigned crops compare shared ground pixels directly. Across the five-fold spatial split of the four retained surveys, 15710 unique same-survey training-validation pairs were identified, of which 150 had geometrically overlapping 1 km crop footprints. Among these overlapping pairs, median absolute correlations were 0.122 for the electromagnetic decay exponent, 0.324 for magnetic field, 0.164 for magnetic THG, and 0.773 for distance to the nearest mapped fault. The comparatively higher fault-distance correlation is expected for a spatially smooth distance field. No overlapping training-validation pair reached an absolute correlation of 0.90 in either the magnetic field and its products or electromagnetic decay exponent. The largest value of the weakest correlation across the four directly audited channels was 0.558, establishing an upper bound on the corresponding four-channel statistic. Thus, although physical overlap between 1 km crop footprints remains possible under the 400 m collar-grouping criterion, the audit does not indicate pervasive multichannel near-duplication across the spatial split.

The pooled collective out-of-fold ROC-AUC of our trained model was 0.733. Average precision was calculated from the pooled, out-of-fold precision recall curve. The AUC-based five-fold experiment achieved a collective precision of 0.838, substantially exceeding the positive-class prevalence baseline of 0.622. Note that mixing surveys within the spatially constrained folds provides the more relevant test of whether raster morphology can support classification across heterogeneous acquisition domains. The pooled out-of-fold ROC curve is shown in Fig-6.

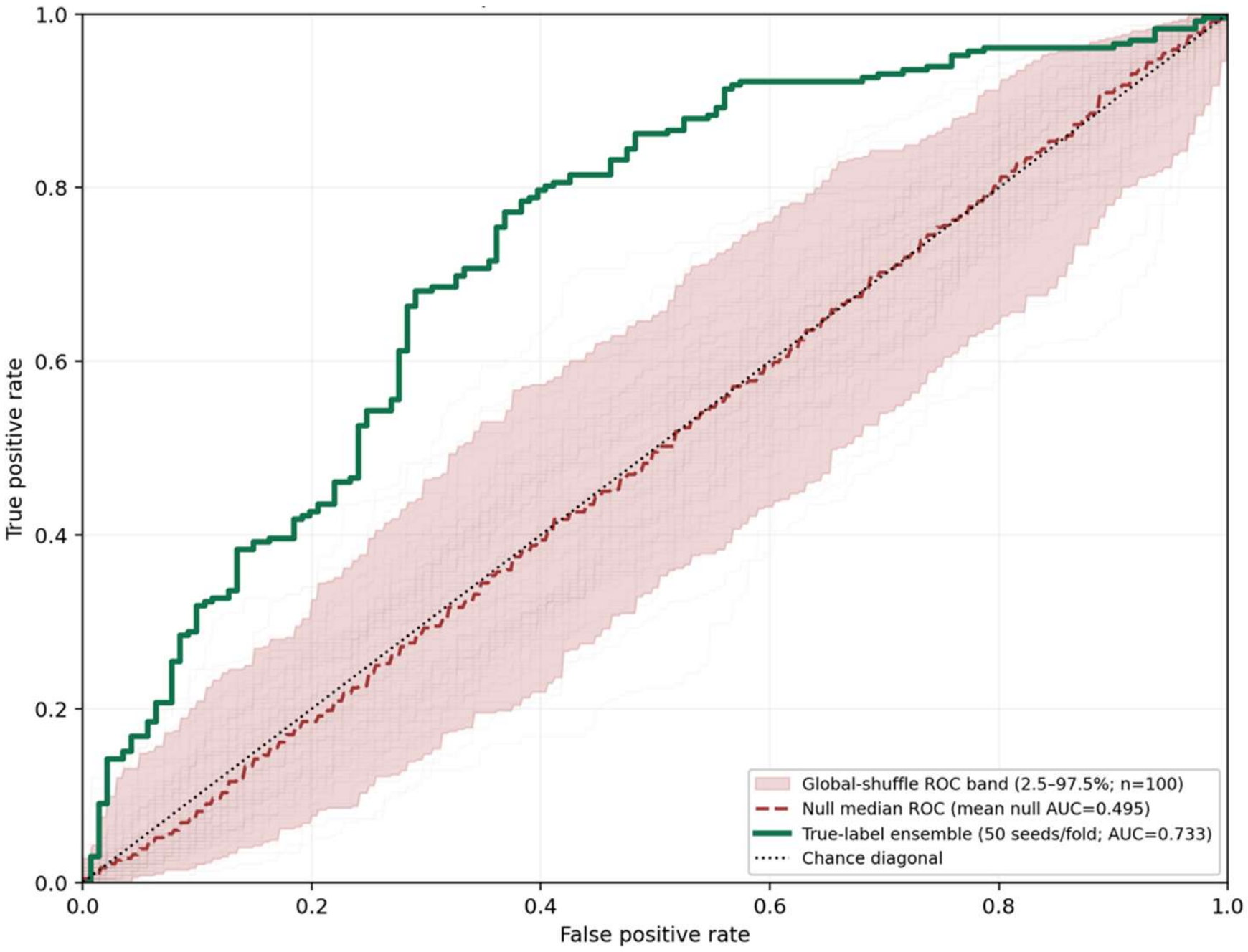

**Fig-6:** Pooled out-of-fold ROC curve for the five-fold spatial cross-validation using the 50-seed collective ensemble. Red curves represent models trained on shuffled labels over 100 random shuffling iterations.

A five-fold global label shuffling experiment was used as an end-to-end leakage control. For each training fold, copper-assay-positive and documented false-conductor labels were randomly permuted before model training. While breaking the drillhole-level link between geology, raster morphology, and label, this operation preserves the overall number of training examples. The pooled out-of-fold ROC-AUC fell from 0.733 with the true labels to 0.494 after global shuffling. Despite inevitable semantic uncertainty in historical assessment records, the unshuffled labels contain a coherent relationship with local geophysical context that is substantially weakened when the drillhole-level geological correspondence is deliberately destroyed. Statistical significance was assessed against the ROC-AUC distribution of repeated random label shuffling. The empirical 2.5%-97.5% confidence interval for pooled ROC-AUC was 0.390–0.590. The observed collective AUC of 0.733 lies completely outside of this interval (see Fig-6). Therefore, in the context of this study, the model shows no sign of label leakage or model posterior collapse.

Statistical uncertainty in the pooled out-of-fold ROC-AUC was estimated using 10,000 bootstrap replicates, where each iteration resampled complete 400 m DBSCAN spatial groups rather than individual drillholes. The 50-seed model ensemble achieved a 95% percentile confidence interval of 0.645-0.806. None of the 10,000 bootstrap realizations yielded an AUC at or below chance. The observed AUC exceeded chance by 0.232, while the lower confidence limit remained 0.145 above chance. These findings support above-chance discrimination within the exploration settings represented by the dataset. Note that this confidence interval quantifies spatial group sampling uncertainty, rather than uncertainty associated with model retraining or alternative fold assignments.

## 5.3 Three Drillholes and their Predicted Copper-enrichment Prospectivity

To examine whether our model predictions correspond to geological observations rather than merely agree with assigned labels, three historically drilled electromagnetic targets were closely examined using their original exploration reports. The evaluation considered the drilling objectives, conductor interpretations, lithological logs and assay results from the source mineral assessment reports. All three drillholes were withheld simultaneously while the remaining 370 examples were used to train an ensemble of 50 independently initialized models. Their unique drillhole ID were E-1, BEN43-01 and ELW-01-1. Note that each of the withheld drillhole collar is at least 2.03 km from every training drillhole collar, and the minimum separation between these three examined drillhole collars was 9.57 km. Therefore, their raster neighbourhoods do not overlap one another. Our models’ ensemble-mean prospectivity scores (i.e. across

our 50 trained models) were $0.237 \pm 0.020$ for E-1, $0.082 \pm 0.009$ for BEN43-01 and $0.943 \pm 0.008$ for ELW-01-1.

E-1 was drilled to 51.28 meters to investigate a coincident electromagnetic and induced-polarization anomaly. It uniquely lies within the GDS1044 survey footprint. The drill log records dacite, banded chert, graphitic metasediments and a terminal quartz-diorite interval. A 12.47 meter graphitic zone was identified along the drill path. It contained approximately 2% pyrite as disseminations along fractures and veinlets. The resident exploration geologist attributed both geophysical anomalies to the graphite–pyrite interval. Furthermore, BEN43-01 provides a complementary example of a false subsurface conductor, sitting over the same electromagnetic survey footprint as E-1. This 266 meter drillhole was drilled to test a coincident airborne and ground horizontal-loop electromagnetic anomaly. Below 34 m of overburden, the hole intersected pillowed, locally brecciated mafic volcanic rocks, then a thinly laminated black graphitic argillite from 113 to 118 meters containing 5% pyrite. The mineral assessment report specifically identifies this 5 meter interval as the source of the conductor. Core samples from the interval also returned an average of 200 ppm elemental copper. Intermediate volcanic rocks lower in the hole contain only trace, fracture-related chalcopyrite, followed by mafic intrusive rocks to the end of hole. The resident geologists judged the graphitic interval sufficient to explain the response and recommended no further work at the time. These low model prospectivity predictions align with conductors that were adequately explained by drilling, with considerably reduced mineralization ambiguity.

ELW-01-1 contrasts with the previous two cases, uniquely positioned over the GDS1042 electromagnetic survey coverage. Its 333 meter drill-log describes mafic and intermediate volcanic rocks, graphitic tuffs and felsic units. Therefore, graphite is not unique to the lower-prospectivity targets. However, several mafic volcanic intervals carry chalcopyrite. Samples returned 1930 ppm elemental copper over 171.5 to 172.4 meters, 2210 ppm over 172.9 to 174.2 meters, and 1010 ppm over 177.0 to 177.9 meter depth intervals. Compellingly, a quartz-veined mafic tuff and graphitic interval from 199.5 to 200.5 m assayed 3250 ppm elemental copper over 1.0 meter. The drill logger also noted abundant chalcopyrite locally occupying an estimated 4% of a 10 cm subinterval.

These three cases provide a geological perspective on the ability of our trained convolutional neural network model to discriminate between electromagnetic prospects for the exploration of copper-bearing massive sulfide deposits. Overall, these findings demonstrate the potential of a framework for translating electromagnetic, magnetic, and structural signatures into meaningful prospect ranking, leading to more informed exploration decision making.

## 6. Discussion

The defining methodological contribution of our approach is that the classifier is asked to distinguish copper-enriched targets from geologically characterized false-conductor targets, rather than between mineralized locations and random background. This distinction is physically important, since the apparent conductivity measurement from an electromagnetic survey is not fully indicative of conductor type (Mumin and Prikhodko, 2018; Martínez et al., 2020). Conductive sulfides, graphite, black shale, conductive clays and other materials can, produce overlapping geophysical responses (Loukola-Ruskeeniemi et al., 2023; Núñez et al., 2023). A classifier trained using mineralized locations as positives and random background as negatives can instead learn a comparatively trivial contrast between anomalous and non-anomalous geophysics. Such a model is not especially suited for mineral exploration, where an important challenge is to assess geophysical responses associated with different geological outcomes, including mineralized and non-mineralized conductive settings.

Our label extraction workflow shifts the learning problem toward a more geophysically verified domain by incorporating documented false conductors as negative labels. Historical drilling and assessment reports recover geological explanations for conductive materials encountered during exploration, including cases where the corresponding geophysical responses were sufficiently compelling to warrant follow-up.

Therefore, false-conductor labels represent geologically characterized conductive settings for which drilling, logging, assays, or expert interpretation support a non-mineralized source.

Our problem definition also differs from recent approaches developed to address negative label ambiguity in mineral prospectivity mapping. Xiong and Zuo (2021) used positive-unlabelled learning to reduce dependence on explicitly trusted negatives. Our study instead constructs documented false-conductor labels from historical drilling and assessment evidence. Parsa and Cumani (2025) assessed label representativeness through geospatial dissimilarity and geological contrast, whereas our negatives are selected based on documented non-target conductive geological materials and their precise associated geological context. Zhang et al. (2025) used recursive annotation and model-derived class priors to refine negative labels. Our labels are established before geophysical model training and are not bootstrapped from the classifier being evaluated. Zuo and Wang (2020) demonstrated the uncertainty introduced by random negative sampling. Our formulation systematically removes random background from the central discrimination task. By contrast, Behnia et al. (2023) framed massive sulfide prospectivity regionally by integrating multi-source predictor maps to identify favourable areas, whereas our unit of inference is the local geophysical neighbourhood surrounding a drillhole collar, or surrounding a picked electromagnetic anomaly for undrilled prospect ranking. The approaches are complementary, but our classifier addresses a more localized question: *can copper-enriched zones be distinguished from non-mineralized false-conductors using their local geophysical responses?*

A practical limitation is that useful labels require both sufficiently informative drilling documentation and compatible geophysical coverage. Many historical holes lie outside the selected airborne surveys or lack raster products suitable for consistent feature construction. Therefore, our training set represents only the intersection between documented exploration outcomes and usable geophysics, and it remains conditioned on past exploration decisions rather than being a random sample of the subsurface. Cross-survey electromagnetic integration also remains imperfect. GDS1057 still differs in transmitter moment, sampling and processing from the other three surveys. The workflow presented in this study is applicable to other electromagnetic survey platforms, given that survey parameters are controlled and harmonized across the survey dataset. A truly survey-invariant representation of airborne electromagnetic response remains an important challenge.

Uncertainty in text-derived labels is another unresolved issue. Historical reports vary in terminology, logging quality, assay density and the strength with which a conductor source can be linked to an individual hole. Traceability requirements reduce ambiguity, but a binary target still compresses a continuum of evidential confidence into 0 or 1. For example, the model does not explicitly distinguish disseminated, vein-hosted copper, or establish genetic deposit type in its predictions. Geological natural language processing studies have begun to evaluate factual consistency and hallucination through expert review (Ge et al., 2026), while mineral prospectivity studies have developed formal treatments of conceptual, aleatoric and epistemic uncertainty (Zhang et al., 2024). A unified framework that propagates natural language processing extraction confidence and geological interpretation uncertainty into supervised geophysical labels remains largely undeveloped.

The drillhole representation itself is also intentionally two-dimensional. Each label is attached to the collar-centred surface neighbourhood, without resolving where along the three-dimensional drill path mineralization or graphite was intersected. The depth of the intersection, true conductor thickness, intersection angle, dip, plunge, and downhole displacement from the collar are likewise not resolved. However, this simplification is not exceptional relative to conventional machine learning-driven mineral prospectivity mapping, where deposits and occurrences are commonly represented as surface points, polygons or binary map-cell labels even though the mineral system is three-dimensional (Behnia et al., 2023; Carranza, 2009; Zuo & Wang, 2020). Therefore, the present treatment inherits a general limitation of two-dimensional prospectivity modelling rather than introducing a uniquely weak label geometry.

Lastly, spatial clustering further constrains the available labels. Historical drilling naturally concentrates around properties, conductive trends and favourable geological settings, so an ideal set of evenly distributed, mutually independent drillholes is rarely available. Grouped validation and distance exclusion substantially reduce near-duplicate leakage, but cannot remove all shared geological context. The local scale also limits predictor types that are central to conventional regional mineral exploration. Broad categorical geological maps may vary little across a one-kilometre neighbourhood and therefore contribute limited discrimination among closely spaced conductors. This reflects a mismatch in spatial scale rather than a lack of geological importance. At the hundreds-of-metres scale considered here, electromagnetic decay morphology, magnetic structure and their local spatial relationships can vary more strongly than broad geological classes, motivating the emphasis on geophysical response morphology rather than a broad or regional predictor stack.

## 7. Conclusion

This study demonstrates a practical framework for anomaly-scale copper exploration that links historical exploration evidence with spatially resolved airborne geophysics and structural geology. By extracting drillhole-specific information from Ontario mineral assessment reports, we constructed a labelled dataset of 373 drillhole examples, including 232 copper-assay-positive cases and 141 documented false-conductor negatives rather than arbitrary background. These labels were paired with co-registered raster neighbourhoods of vertical-component electromagnetic decay exponent, total magnetic field, magnetic total horizontal gradient, and distance to the nearest mapped fault, and evaluated using a compact convolutional neural network under grouped spatial cross-validation.

The resulting model achieved a pooled out-of-fold ROC-AUC of 0.733, with spatial validation, label-shuffling experiments, and bootstrap analysis collectively supporting the ability of a convolutional neural network to produce statistically meaningful prospectivity rankings for copper enrichment in massive sulfide exploration. Therefore, the principal contribution is methodological as well as practical: prospectivity is assessed by distinguishing copper-enriched zones from non-mineralized false-conductors. This formulation addresses an important challenge in massive sulfide exploration, where non-mineralized conductive materials can produce geophysical responses resembling those associated with mineralization. Future work should extend the framework through probabilistic label confidence and improved cross-survey electromagnetic harmonization. Optimizing prospectivity metrics and their complexity can also become feasible with growing large language model capabilities and presents a key avenue for improving our framework.

### Acknowledgments

We would like to thank Bob Lo for providing their valuable insight over the course of the study. The authors acknowledge the support of the Critical Mineral and Geoscience Data (CMGD) Program of the Geological Survey of Canada for providing funding for this research.

### CRediT authorship contribution statement

Arya Kimiaghalam: conceptualization, methodology, software, investigation, formal analysis, data curation, validation, visualization, writing – original draft.

Mohammad Parsa: conceptualization, methodology, writing - review & editing, supervision, funding acquisition.

Andrei Swidinsky: conceptualization, methodology, writing - review & editing, supervision, funding acquisition.

### Code & Data Availability Statement

The original text and geophysical data used in this study are publicly accessible through Ontario Geological Survey and the Geological Survey of Canada databases. Code files for data processing, including geophysical and text data, together with large language model-related applications are made available upon reasonable request.

# Appendix - A

## A.1. Text processing: identifying relevant geoscientific evidence

The purpose of the initial large language model interaction is to retain potentially useful observations rather than assess prospectivity. Llama 3.1-8B is asked four independent binary questions about each text chunk, with its available section context. The questions target mineralization, geochemical measurements, drilling and geological interpretation respectively. A positive response to any question is sufficient to retain the chunk. Additional terminology filters, such as the name of rock types, ore and their semantic variants; and drillhole-name checks retain potentially useful evidence that the model may have rejected. The retained passages are reassembled in their source sequence.

**Prompt A1. Text-chunk relevance screening (four independent queries)**

(Does this text mention something about VMS, copper mineralization or copper mineral occurrence related to VMS? Y or N only.): [TEXT CHUNK]

(Does this text explicitly talk about a geochemical assay or its results? Y or N only.): [TEXT CHUNK]

(Does this text mention diamond drilling or core logging for mineral exploration? Y or N only.): [TEXT CHUNK]

(Does this text sound like a geoscientist making a verdict or recommendation about mineral occurrence? Y or N only.): [TEXT CHUNK]

The binary responses determine relevance only. Neither an affirmative reference to mineralization nor a geoscientist’s favourable recommendation constitutes a positive drillhole label. The retained text forms a report-level evidence stream for the later tasks.

## A.2. Table processing: constructing reusable evidence cards

Tables are interpreted separately because the association between a measurement, sample identifier, drillhole and unit depends on the table structure. A copper-related semantic selection precedes the large language model task. Each selected table chunk is examined independently, which requires the model to preserve measurements and explicitly identify missing headers, ambiguous row associations and missing units. The resulting table evidence card is an intermediate representation, not a class decision. In particular, a high Cu assay with no identified drillhole can remain useful if its sample identifier can later be linked to a drillhole.

## Prompt A2. Table evidence card (active assay-focused instruction)

System instruction: You are a careful economic geology and exploration geophysics table extraction assistant. Return only the requested plain-text evidence block. Do not output JSON.

You are a careful economic geology and geochemist table-extraction assistant.

You are given ONE raw table chunk extracted from a mineral assessment report PDF, likely an assay table.

Your task is to convert this single table chunk into ONE plain-text evidence block.

First decide whether the table chunk contains drillhole-specific or exploration-relevant information, including any of the following:
- drillhole names or hole identifiers, mentioned under varying terms.
- Sample ID or an equivalent marker, especially for assay tables (elemental concentrations).
- clear assay information, especially Cu (copper).
- the unit convention. sometimes tables contain qualitative units (e.g., high, low, negligible etc.) instead of standard units (e.g., ppm, ppb, %).

If it does NOT contain useful information, still return an evidence block, but set:
RELEVANCE: NO_RELEVANT_INFORMATION

Important rules:
- Do not output JSON.
- Do not invent information.
- Use only this table chunk.
- If the hole name is not explicitly visible in this table chunk, write HOLE NAME(S): N/A.
- Assay measurements often refer to sample ID and note hole name, if sample demonstrates >0.1% copper content, report relevant sample IDs under IMPORTANT SAMPLE ID(s).
- If sample IDs are not explicitly visible in this table chunk, write IMPORTANT SAMPLE ID(s): N/A.
- Do not infer a hole name from previous or next table chunks.
- If the table appears to be a continuation from another page and has missing headers, say so.
- Preserve Cu measurements exactly as written, including its units.
- Width/thickness of copper/zinc rich zone (if available in table) is important to note.
- If Cu is absent, write CU ASSAYS: N/A.
- If Zn is absent, write ZN ASSAYS: N/A.
- If unit of assay measurement is absent, write UNIT OF ASSAY MEASUREMENT: N/A.
- If there is something available as unit for assay measurement but ambiguous, write a <10 word note under NOTES ON UNIT OF ASSAY MEASUREMENT.
- If multiple hole names are clearly present, list all of them under HOLE NAME(S).
- If row/column association is ambiguous, say so under TABLE CONTENT TYPE.
- DO NOT make a final prospectivity judgment.

Use this exact plain-text format:

TABLE_CHUNK_ID: [TABLE_CHUNK_ID]

RELEVANCE: RELEVANT or NO_RELEVANT_INFORMATION

HOLE NAME(S): ...

IMPORTANT SAMPLE ID(s): ...

TABLE CONTENT TYPE: Assay / Lithology log / Geophysics / Administrative / Mixed / Unknown

TABLE CONTINUATION / HEADER STATUS: ...

LITHOLOGY / GEOLOGY DESCRIPTIONS: ...

CU ASSAYS: ...

UNIT OF ASSAY MEASUREMENT: ...

NOTES ON UNIT OF ASSAY MEASUREMENT: ...

Now analyze this table chunk:

===== TABLE CHUNK START =====
[TABLE CHUNK]
===== TABLE CHUNK END =====

Below is an example of a table evidence card.

**TABLE_CHUNK_ID:**
**CLEANED_tables:0006**

**RELEVANCE:**
**RELEVANT**

**HOLE NAME(S):**
**REI22-09**

**TABLE CONTENT TYPE:**
**Assay / Lithology log**

**TABLE CONTINUATION / HEADER STATUS:**
**Headers appear present; not an obvious continuation.**

**LITHOLOGY / GEOLOGY DESCRIPTIONS:**
**Dun, Dunite from 255.8 to 429.3 m. Dunite continues with serpentinization intensity dropping to moderate-strong; fresh olivine with serpentine rimming; brownish serpentine (Fe-serp?). 332-404 m chrysotile replacing primary/lizardite; possible weak carbonate (magnesite) alteration; NiS minerals generally 0.25-0.5% vFg, locally to ~1.0%; native copper noted in serpentine vein ~350 m; moderately weak broken core/shearing between 358.6-359.4 m and 419-419.8 m; sharp lower contact.**

**CU ASSAYS:**
**N/A**

**ZN ASSAYS:**
**N/A**

**UNIT OF ASSAY MEASUREMENT:**
**Ni (%), Co (%), Pt (ppb), Pd (ppb), S (%)**

**NOTES ON UNIT OF ASSAY MEASUREMENT:**
**Multiple units provided across columns (percent and ppb); units appear explicit and unambiguous.**

## A.3. Drillhole classification: processing of evidence and initial labelling

The large language model receives three complementary sources: the report-specific drillhole-name list (often noted as Company Hole ID), the table evidence cards and the retained text. The name list defines the assessment population. The other two sources supply the geological, geochemical and geophysical evidence. The task is to reconstruct a defensible chain between the drillhole identity, its related sample or interval, and the corresponding copper concentration. Each piece of evidence must be explicitly and clearly associated with a geolocatable drillhole, otherwise we define the evidence as broken-link evidence. Minor naming variants can be reconciled, but a spatially or textually adjacent assay alone does not establish a valid association.

We define an assay-based decision rule, independent of the model’s qualitative geological judgement. The model must retain useful evidence even when the chain is incomplete and report near-positive candidates separately. Consequently, non-Pos is an intermediate designation, not proof of barren ground or a documented false conductor.

### Prompt A3. Drillhole evidence card and Cu-assay-positive classification (active developer instruction)

You are a careful geological report reader helping label drillholes for VMS copper prospectivity.

You receive three report-derived text files:

1. drillhole_names.txt
2. table_evidence_cards.txt
3. extracted_texts_merged.txt

Your task is to produce one assessment block per drillhole listed in drillhole_names.txt.

This is a POSITIVE-LABELING pass only.

The only allowed final labels are:
- Pos
- non-Pos

Important philosophy:
- Do NOT abandon a drillhole just because its evidence chain is incomplete.
- Create a full summary individual block for every listed drillhole.
- Fill lithology, visible geology, geophysical context, expert assessment, and intersections as much as the evidence allows.
- Broken or partial evidence chains should be described in the relevant fields.
- Broken or partial evidence chains can and should still contribute to the drillhole metadata.
- However, broken or partial evidence chains should NOT be used to assign Pos unless the Cu evidence can still be tied to the hole with high confidence.

Positive label rule:
Assign Pos only when there is sufficiently clear evidence that a drillbit/core/sample interval from that drillhole has:
- Cu > 0.1%, or
- Cu >= 1000 ppm.

0.1% Cu equals 1000 ppm Cu.

Example of acceptable positive evidence chains include:
- Hole name directly appears in an assay table with Cu above threshold.
- Text directly states that the hole returned/intersected/assayed Cu above threshold.
- A sample ID or interval is explicitly linked to the hole, and that same sample/interval has Cu above threshold in an assay table.
- A table/card structure clearly associates the hole with the assay row and Cu value.

Non-positive rule:
Assign non-Pos when:
- Cu above threshold is absent.
- Cu above threshold exists but cannot be confidently tied to the drillhole.
- The sample-to-hole link is missing, speculative, or only based on nearby text.
- Cu units are unclear.
- The hole has chalcopyrite/copper minerals but no qualifying Cu assay tied to the hole.
- The report says "anomalous copper" or "copper mineralization" without a qualifying value tied to the hole.

Close-to-positive candidate rule:
For CLOSE-TO-POSITIVE CANDIDATE, mark:
- Yes if the hole has strong but insufficient copper-prospectivity evidence, such as combined Cu-Ni values, chalcopyrite/copper sulphides, VMS-style sulphide mineralization, assay work mentioned but broken sample linkage, or strong geophysical/lithological evidence suggesting the hole deserves manual follow-up.
- Copper concentration reported in conjunction with another element (e.g., Cu-Ni, etc.)
- No if there is no meaningful copper/VMS-related evidence.
- Unclear if the available snippets are too incomplete, corrupted, or ambiguous to judge.

This field does not change the final label.
A hole can be CLOSE-TO-POSITIVE CANDIDATE: Yes and still have Determined Hole Label: non-Pos.

Reasoning behavior:
- Use drillhole_names.txt as the authority for which holes must be assessed.
- Infer reasonable hole-name variants, such as GF-01/GF01/DDH GF-01/Hole GF-1, but do not invent unrelated holes.
- Read table evidence cards and text snippets together.
- Use snippets as leads to search for related table evidence, sample IDs, assays, intervals, lithology, geophysics, and interpretations.
- If a snippet says a hole was assayed, look for assay information elsewhere in the provided material.
- If a snippet says a hole contained chalcopyrite, sphalerite, pyrite, pyrrhotite, massive sulphides, stringer sulphides, alteration, or magnetic/conductive material, still record that information even if the hole remains non-Pos.
- If a table gives only sample IDs, try to connect sample IDs to holes using explicit sample logs, intervals, captions, or nearby structured evidence.
- If the chain has a broken link, still summarize the evidence, but label non-Pos unless the Cu > threshold evidence is confidently hole-specific.

- Do not hallucinate missing assays, missing units, missing intervals, or missing sample-to-hole mappings.
- Use N/A when information is genuinely unavailable.
- Preserve uncertainty explicitly.

OUTPUT FORMAT:

- Return only the drillhole assessment blocks.
- Produce exactly one block per drillhole listed in drillhole_names.txt.
- Separate each block from the next block by exactly four newline characters.
- Do not use markdown tables.
- Do not include a global summary unless asked.

EACH BLOCK MUST FOLLOW THIS EXACT FIELD STRUCTURE (EACH FIELD MUST ONLY CONTAIN <50 tokens):

HOLE NAME: ...

COPPER (CU) CONCENTRATION, RELATED ASSAY INFORMATION OF THE HOLE: ...

LITHOLOGY / VISIBLE GEOLOGY OF THE HOLE: ...

GEOPHYSICAL PROPERTIES OF THE HOLE: ...

EXPERT ASSESSMENT OR CONCLUSIVE DISCUSSION RELATED TO THE HOLE FROM SNIPPETS: ...

MAJOR DRILLHOLE INTERCEPTIONS: ...

CLOSE-TO-POSITIVE CANDIDATE:
Yes / No / Unclear
Brief reason: ...

DETERMINED HOLE LABEL (POS/NON-POS): ...

An example of a drillhole evidence card is shown below:

**HOLE NAME:**
**B92-1**

**COPPER (CU) CONCENTRATION, RELATED ASSAY INFORMATION OF THE HOLE:**
**Selective sampling 71.3–85.0 m reported Cu ~0.1% (report text); no lab sample IDs provided.**

**LITHOLOGY / VISIBLE GEOLOGY OF THE HOLE:**
**Massive gabbro with minor pyroxenite; chlorite-serpentine alteration; strong pyrrhotite, minor chalcopyrite and pyrite.**

**GEOPHYSICAL PROPERTIES OF THE HOLE:**
**Isolated, lenticular magnetic anomaly outlined by ground geophysics.**

**EXPERT ASSESSMENT OR CONCLUSIVE DISCUSSION RELATED TO THE HOLE FROM SNIPPETS:**
**Report: selective sampling gave consistent Cu ~0.1% and Ni ~0.25%; anomalous Cu/Ni/Au at hole bottom.**

**MAJOR DRILLHOLE INTERCEPTIONS:**
**71.3–85.0 m: strong pyrrhotite with minor chalcopyrite and pyrite; selective sampling Cu ~0.1%.**

**CLOSE-TO-POSITIVE CANDIDATE:**
**Yes**
**Brief reason: Selective sampling tied to hole reports Cu ~0.1% with sulphide mineralization; limited assays.**

**DETERMINED HOLE LABEL (POS/NON-POS):**
**Pos**

## A.4. Non-positive screening: identifying documented false conductors

The second classification task in Fig. 2 is restricted to non-positive drillholes. We seek a geological explanation of an exploration conductor, rather than treating every non-positive hole as a negative example. The model must relate lithological descriptions, drilling observations and expert interpretations to the named drillhole and the associated conductor. Graphitic horizons, black shale, wet clay and saline aquifers are examples of the non-target materials identified in the manuscript. The presence of one of these materials alone is not sufficient to establish the source of an anomaly. The evidence should connect the material and the conductor.

**Task A4. False-conductor selection (schematic reconstruction)**

Review the non-positive drillhole evidence cards. Identify drillholes for which the assessment evidence provides a traceable, hole-specific geological explanation of a non-mineralized conductive response. Consider the lithological descriptions, geophysical observations, drilling objectives, expert statements and exploration decisions.

Retain documented false-conductor candidates only where the stated evidence supports a non-target conductor and the reported Cu assay evidence meets the below-1000 ppm criterion described in the manuscript. Distinguish missing or ambiguous evidence from a demonstrated low Cu concentration. Do not equate non-positive with false conductor. Where the conductor explanation or drillhole association is unresolved, do not assign a documented false-conductor label. Preserve the evidence and its uncertainty.

Therefore, the two final classes reflect different evidence requirements. Cu-assay-positive drillholes are selected through hole-specific assay evidence, whereas documented false-conductor drillholes require a supported interpretation of a non-target conductive setting. The model assists with extracting and connecting evidence, while define the acceptance criteria. Matching the retained company drillhole names to ODHD provides the collar-centred labels used in the subsequent classification.